\documentclass{article}

\usepackage{microtype}
\usepackage{graphicx}
\usepackage{accsupp}
\usepackage{booktabs}
\usepackage{array}
\usepackage{hyperref}

\usepackage[preprint]{icml2027}
\hypersetup{pdfsubject={},pdfauthor={Xuanrui Huang}}

\usepackage{amsmath}
\usepackage{amssymb}
\usepackage{mathtools}
\usepackage[capitalize,noabbrev]{cleveref}
\usepackage{xcolor}

\icmltitlerunning{Evaluation Ceilings Depend on the Conditions of Repetition}
\begin{document}

\twocolumn[
  \icmltitle{Evaluation Ceilings for Perturbation-Response Models Depend on the Conditions of Repetition}

  \begin{icmlauthorlist}
    \icmlauthor{Xuanrui Huang}{nus}
  \end{icmlauthorlist}
  \icmlaffiliation{nus}{National University of Singapore, Singapore}
  \icmlcorrespondingauthor{Xuanrui Huang}{huangxuanrui@u.nus.edu}
  \icmlkeywords{perturbation prediction, virtual cell, evaluation, noise ceiling, reproducibility, Perturb-seq}
  \vskip 0.3in
]

\printAffiliationsAndNotice{}

\begin{abstract}
Benchmarks of perturbation-response models judge a model against a split-half ceiling, the agreement between two random halves of one run's cells, and on it some report that models match the experiment itself and others that they cannot beat the mean response. But the two halves share every condition of the run: they are pseudoreplicates, not a repeat of the experiment. Measurement science grades repeats by the conditions they change, so we measure real repeats at three levels of repetition (the same run, the same laboratory later, another laboratory) in public genetic and chemical screens of cell lines, stem cells and primary cells, after removing the noise of sampling finitely many cells. In every pair examined, a repeat of separately grown cells falls short of the split-half ceiling, and sequencing more cells does not close the gap; a repeat in the same run or laboratory falls short by about a fifth and one in another laboratory by more than half. A prediction whose training data come from the test data's own run shares run-specific effects with the test data: on a chemical screen a published method scores above the split-half ceiling when built from the test data's own plate and loses two-fifths of that score when built from a replicate plate. A score at the split-half ceiling therefore shows that a model can fill in conditions missing from a run already made; predicting the laboratory's next screen, or a screen made elsewhere, has a lower ceiling. We give the ceiling at each level, an estimator that needs only two screens, and rules for choosing the level a claim requires.
\end{abstract}

\section{Introduction}
\label{sec:intro}

A central aim of machine learning for cell biology is a model that predicts how cells respond to perturbations that have not been measured, so that some experiments can be run \emph{in silico} \citep{bunne2024,roohani2025}. Benchmarks judge such a model against a ceiling taken from the test data themselves: the cells that received each perturbation are split at random into two halves, and the agreement of the halves is reported as ``an unbiased upper bound on how well any model could score on this dataset'' \citep{celleval2026}; the 2026 Virtual Cell Challenge places ``the mean of five random half-splits of the real data'' at the top of its scale \citep{arc2026wrapup}. We call the measurement used as test labels the \emph{test data}, and the agreement of its random halves the \emph{split-half ceiling}. A \emph{run} is one execution of an experiment, with its cells perturbed, cultured, harvested and sequenced together, and a \emph{screen} is the dataset of one run. Against this ceiling the field reaches opposite conclusions. Some models are reported to have reached the experiment: TxPert ``approaches the performance of split-half experimental reproducibility'' for unseen genetic perturbations \citep{wenkel2026}, and on a chemical screen a model scores above its half-sample reference, a split-half ceiling, which its authors take to mean that ``performance on these evaluation metrics is saturated'' \citep{svensson2026}. Others find that deep models do not outperform simple baselines \citep{ahlmanneltze2025,wenteler2025,wu2025perturbench}, and that the experiment's own data do no better: in the genome-wide K562 screen a random half of each perturbation's cells, the technical duplicate, underperforms the mean response of all perturbations on mean squared error for about 95\% of perturbations \citep{miller2026,mejia2026}.

\begin{figure*}[t]
  \centering
  \BeginAccSupp{method=escape,Alt={Overview in three panels. Panel a, a schematic: the test data are cells of one culture in one run in one laboratory; random halves stay in that culture, a replicate well is another culture of the same run, a second screen is a later run of the same laboratory, and another screen comes from another laboratory. Panel b, bars of the fraction of the split-half ceiling a repeat reaches: same culture 1.00, same run 0.80 to 0.89, same laboratory 0.79 to 0.81, another laboratory 0.36 to 0.43. Panel c, lines for two models on Tahoe-100M: the rebuilt Rhaister prediction scores 1.07 and 1.16 of the split-half ceiling from the test plate and 0.64 and 0.71 from the other plate; retrained STATE scores 0.49 and 0.48 from the test plate and 0.25 and 0.30 from the other plate.}}\includegraphics[width=\textwidth]{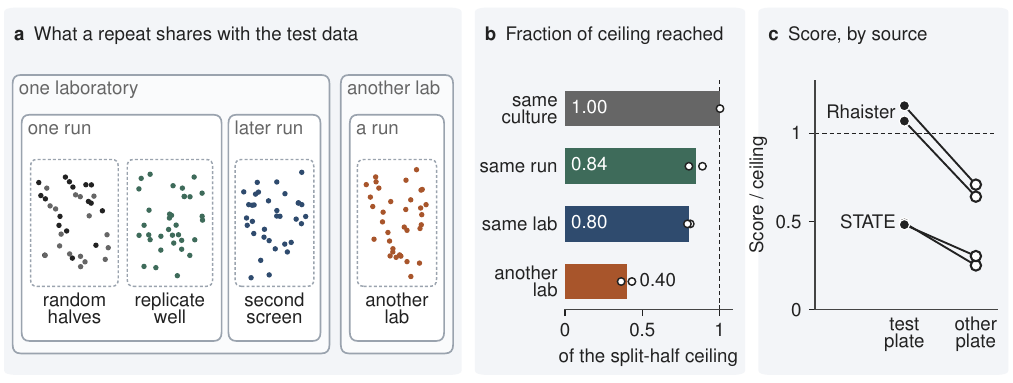}\EndAccSupp{}
  \caption{\textbf{A ceiling is the agreement of the test data with a repeat; repeats that share less with the test data reach less of the split-half ceiling, and so do predictions whose sources share less.} (a) The test data are the cells of one culture, in one run, in one laboratory. Random halves stay within that culture; a replicate well is another culture of the same run, a second screen a later run of the same laboratory, and then comes another laboratory. (b) The fraction of the split-half ceiling that a repeat reaches, by level: bars, mean of the pairs shown as circles; the same-culture bar is sequencing lanes of one culture (\cref{sec:ladder}). (c) A prediction scores at the level of its sources: two models on Tahoe-100M, the few-shot predictor Rhaister \citep{svensson2026} and the trained model STATE \citep{adduri2026}, built or trained from the test plate (filled) or from the other plate (open), with either plate as the test data (\cref{sec:sources}). Colours name the level of the repeat in all figures.}
  \label{fig:overview}
\end{figure*}

Both readings take the split-half ceiling for what a repeat of the experiment would reach. It is not. Two random halves of one run are pseudoreplicates: cells nested within one experimental unit, not independent replicates \citep{zimmerman2021,squair2021}. They share the transduction or treatment, the culture, the well, the day of harvest and the laboratory. A repeat changes some of these, and measurement science grades repeats by which: the same run (\emph{repeatability}), the same laboratory at another time (\emph{intermediate precision}), and another laboratory (\emph{reproducibility}) \citep{jcgm2012vim}. Each level is the ceiling for a different claim about a model: predicting conditions missing from a run already made; predicting the laboratory's next screen, which is the sense in which a model is said to reach the experiment; and predicting a screen made in another laboratory (\cref{sec:line}). That a repeat agrees less than pseudoreplicates is expected, and one such pair has been reported \citep{nadig2025}; how far each level falls, whether more cells recover the loss, and what it does to published claims have not been measured.

We measure this on public pairs of single-cell screens that measure the same perturbations twice and document what differs between the two measurements: genetic screens in K562 cells, induced pluripotent stem cells (iPSCs) and primary CD4$^{+}$ T cells, and chemical screens across three and across 50 cancer cell lines, with the noise of sampling finitely many cells removed (\cref{sec:line}). In every pair examined, a repeat of separately grown cells falls short of the split-half ceiling, whereas sequencing lanes of one culture reach it, and the further the repeat, the further it falls (\cref{fig:overview}b, \cref{fig:ladder}). The loss does not shrink as more cells are used, is seen on every metric examined, and remains for the most reliably measured perturbations (\cref{sec:ladder}): it is a difference between experiments, not sampling noise. It amounts to about a fifth of the ceiling within a run or a laboratory and to more than half across laboratories.

The levels change what published scores mean (\cref{sec:consequences}). A prediction built from the test data's own run shares run-specific effects with the test data, so reaching the split-half ceiling within one screen supports predicting conditions missing from that run, not predicting the next screen. On the Tahoe-100M chemical screen, a published method scores above the split-half ceiling when built from the test data's own plate and loses two-fifths of that score when built from the replicate plate. The mean response, in turn, is hard to beat because, when one half of the cells is scored against the other, most of the mean's error is sampling noise in the test data; with that noise removed, a second screen has a third of the mean's error (\cref{sec:metrics}).

We contribute (i) a graded ceiling, each level tied to the claim it supports, with an estimator that needs only two screens; (ii) its measured values in genetic and chemical screens; and (iii) a reading of published claims against it, with rules for setting a ceiling. The code and the result file behind every number will be released with the published version (\cref{app:software}).

\section{The split-half ceiling is the agreement of pseudoreplicates}
\label{sec:line}

A ceiling is the agreement of the test data with a repeat of its own measurement. The split-half ceiling takes as that repeat the other half of the same run's cells, and every benchmark we examined computes it this way (\cref{tab:lines}). The two halves differ only in which cells were sampled, so the split-half ceiling says how precisely the test data are sampled. As a measure of what a repeat of the experiment reaches, it errs in two opposite directions. Half depth lowers it: most benchmarks score one half of a perturbation's cells against the other \citep{mejia2026,miller2026,svensson2026,wenkel2026}, which adds sampling noise that the full data do not have; others remove this error by extrapolating to the full number of cells \citep{celleval2026,wang2026reliable}. Shared conditions raise it, however it is computed, because both halves come from one run. More cells remove the first error but not the second. Separating them needs a real repeat.

\begin{table}[t]
\caption{\textbf{How benchmarks compute the split-half ceiling.} All draw both sides from one run of one screen, so both sides share its conditions; they differ only in depth. Half depth: one half scored against the other (lowered by sampling noise); full depth: extrapolated by Spearman--Brown.}
\label{tab:lines}
\centering
\footnotesize
\setlength{\tabcolsep}{2.5pt}
\begin{tabular}{@{}p{0.32\columnwidth}p{0.48\columnwidth}l@{}}
\toprule
Benchmark & Split-half ceiling from & Depth \\
\midrule
cell-eval \citep{celleval2026} & disjoint random halves & full \\
Virtual Cell Challenge \citep{arc2026wrapup} & mean of five random half-splits & half \\
TxPert \citep{wenkel2026} & random halves within batch, several seeds & half \\
Rhaister \citep{svensson2026} & two equal halves per context, perturbation and batch & half \\
\citet{mejia2026,miller2026} & one random half (technical duplicate) & half \\
\citet{wang2026reliable} & median of 100 random half-splits & full \\
\citet{cole2026} & bootstrap over batches and cells, 0.9 quantile & full \\
\bottomrule
\end{tabular}
\end{table}

\paragraph{Levels of repetition.} Real repeats are ordered by the conditions they share with the test data (\cref{fig:overview}a), and each level is the repeat that one claim about a model needs. Cells grown separately in the same run (repeatability) correspond to predicting conditions missing from a run already made. A second screen in the same laboratory at another time (intermediate precision) corresponds to predicting the laboratory's next screen. A screen in another laboratory (reproducibility) corresponds to predicting a screen made elsewhere. Pseudoreplicates correspond to no claim, and we use them only to remove sampling noise.

\paragraph{The fraction of the split-half ceiling a repeat reaches.} Let $y^{A}_i$ be the response to perturbation $i$ in the test data $A$, and $y^{B}_i$ its response in a repeat $B$. Each response is a vector over readout genes: the expression of the perturbed cells minus that of the control cells of the same measurement, centred over the perturbations of that measurement, which removes the response that all of them share (\citealp{vinastorne2025}; \cref{app:data}). Split the cells of each measurement at random into halves $A_1, A_2$ and $B_1, B_2$. Let $c_A$ and $c_B$ be the mean correlation between the two halves of each measurement, and $x$ the mean correlation between a half of $A$ and a half of $B$. Sampling noise lowers all three and cancels in their ratio, so
\begin{equation}
\rho = \frac{x}{\sqrt{c_A\, c_B}}
\label{eq:rho}
\end{equation}
is the correlation between the true responses of the two measurements \citep{spearman1904,maier2026noise}. The split-half ceiling at full depth is $C_{\mathrm{split}} = 2c_A/(1+c_A)$ \citep{spearman1910,brown1910}. A repeat with as many cells as the test data would therefore agree with the test data at
\begin{equation}
a_{\mathrm{parity}} = \rho\,C_{\mathrm{split}}.
\label{eq:parity}
\end{equation}
So $\rho$ is the fraction of the split-half ceiling the repeat reaches. More cells change $x$, $c_A$ and $c_B$ but not $\rho$: a difference between experiments lowers $\rho$, and more cells do not remove it. A prediction that agrees with the test data at $a_{\mathrm{parity}}$ agrees with it as well as a repeat at that level does: it has reached parity with the repeat, and we call $a_{\mathrm{parity}}$ the ceiling at that level. We take parity as the ceiling because matching the repeat is what a claim at that level asserts. A prediction has no sampling noise of its own, so it can in principle score above parity, up to the bound of \cref{app:bound}; a score above that bound is the signal that the prediction shares with the test data something the repeat does not.

\begin{figure*}[t]
  \centering
  \BeginAccSupp{method=escape,Alt={Seven panels. Panels a to d are scatter plots, one point per perturbation, of agreement with the repeat against agreement between random halves: other lanes of one K562 culture lie on equality, slope 1.00; sci-Plex3 replicate wells, slope 0.80; a second K562 screen in the same laboratory, slope 0.81; a K562 screen from another laboratory, slope 0.36. Panel e: the fraction stays at 0.80 to 0.81 in K562 and 0.75 to 0.79 in sci-Plex3 at an eighth, a quarter and half of the cells. Panel f: by tenths of reliability the fraction rises from 0.65 to 0.88 within a laboratory, and by thirds from 0.27 to 0.41 for another laboratory. Panel g: on Pearson, Spearman, top-100 overlap, sign agreement and discrimination the second screen keeps 0.65 to 0.88 of the half-to-half score and another laboratory 0.22 to 0.33.}}\includegraphics[width=\textwidth]{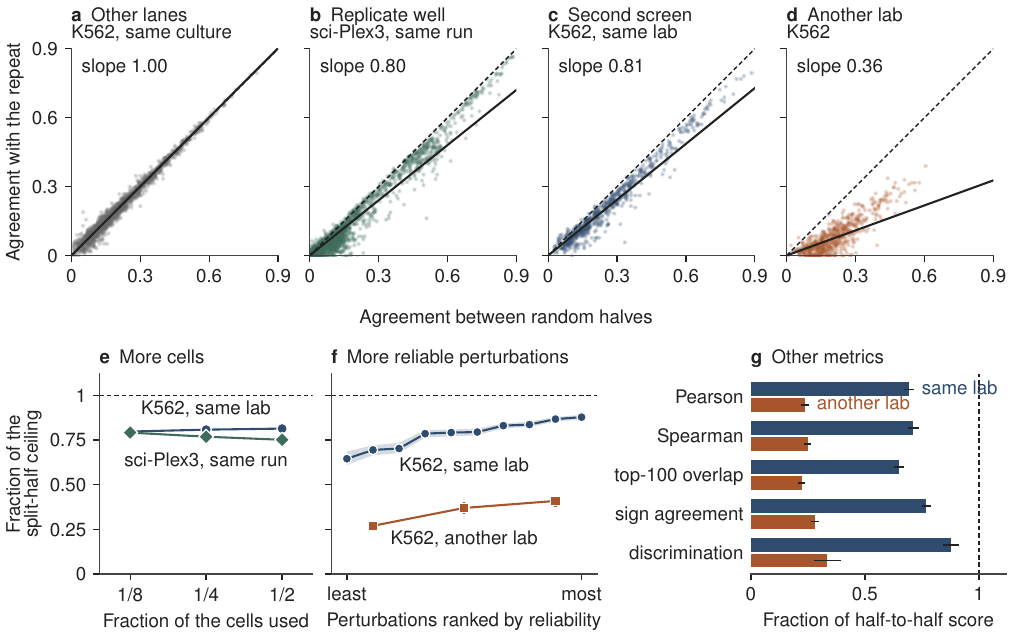}\EndAccSupp{}
  \caption{\textbf{Real repeats fall short of the split-half ceiling perturbation by perturbation, and the loss stays with more cells, at every level of reliability and on every metric examined.} (a--d) One point per perturbation (b: per cell line--condition unit): agreement between random halves, the geometric mean of the two measurements' half-to-half correlations, against agreement between a half of the test data and a half of the repeat. Dashed: equality. Solid: slope $\rho$ of \cref{eq:rho}. (e) $\rho$ at an eighth, a quarter and half of the cells. (f) $\rho$ by tenths of reliability, measured in independent cells, for the two K562 screens of one laboratory, and by thirds for another laboratory. (g) The score of the repeat as a fraction of the half-to-half score on five metrics, at equal half depth: second K562 screen (blue), another laboratory (orange). Bars and bands: 5th--95th percentiles over bootstrap resamples. All pairs: \cref{fig:pairs}.}
  \label{fig:ladder}
\end{figure*}

\paragraph{Checks.} Pairing each perturbation in $A$ with a different one in $B$ gives $\rho$ of at most $0.02$ in the K562 pairs of \cref{fig:ladder}, in sci-Plex3 and in Tahoe-100M, and in simulations with known true responses \cref{eq:rho} recovers $\rho$ within $0.03$ (\cref{app:sim}). Intervals are 5th--95th percentiles over bootstrap resamples of perturbations within a pair, or of conditions in chemical screens; they do not include variation between pairs.

\section{Real repeats fall short of the split-half ceiling}
\label{sec:ladder}

\subsection{The further the repeat, the further it falls}
\label{sec:conditions}

A repeat reaches less of the split-half ceiling the more conditions it changes. We measure each level on public pairs of screens that measured the same perturbations twice and document what differs between the two measurements (\cref{tab:pairs}; \cref{fig:ladder}a--d).

\begin{table}[t]
\caption{\textbf{Pairs of measurements, by level.} Units: perturbations, or line--condition pairs in chemical screens, with at least 10 cells in every half. Ceilings for every pair, and pairs that change the guide RNA or the donor, in \cref{tab:ceilings}.}
\label{tab:pairs}
\centering
\footnotesize
\setlength{\tabcolsep}{2.5pt}
\begin{tabular}{@{}p{0.30\columnwidth}p{0.50\columnwidth}r@{}}
\toprule
Repeat & Conditions changed & Units \\
\midrule
\multicolumn{3}{@{}l}{\emph{Same culture (pseudoreplicates)}} \\
Other lanes & 10x lane; K562 & 1{,}541 \\
\multicolumn{3}{@{}l}{\emph{Same run (repeatability)}} \\
Replicate well & well, plate; sci-Plex3 & 2{,}228 \\
Replicate transduction & transduction, culture; THP-1 & 24 \\
\multicolumn{3}{@{}l}{\emph{Same laboratory, another time (intermediate precision)}} \\
Second screen & day of harvest (6 or 8), library (essential or genome-wide); K562 & 611 \\
 & vector, guides, 10x chemistry, year; K562, 2016 & 45 \\
 & pool of lines, library; iPSC & 277 \\
\multicolumn{3}{@{}l}{\emph{Same laboratory, conditions not stated}} \\
Replicate plate & well, plate; Tahoe-100M & 4{,}489 \\
\multicolumn{3}{@{}l}{\emph{Another laboratory (reproducibility)}} \\
Another lab & lab, chemistry (fixed-cell probes), CRISPRi construct, library, day, cell stock; K562 & 611 \\
 & lab, iPSC line, filtering; iPSC & 114 \\
 & lab, platform, dose (twofold), cell stock; A549, chemical & 78 \\
\bottomrule
\end{tabular}
\end{table}

\paragraph{Within one culture nothing is lost.} As a control, we split one K562 screen \citep{replogle2022} by sequencing lane. Odd and even lanes draw cells from one culture, so they are pseudoreplicates, and they reach $1.00$ of the split-half ceiling: the steps that follow the culture, library preparation and sequencing, cause no loss.

\paragraph{Cells grown separately in the same run already lose.} A replicate well of the sci-Plex3 chemical screen reaches $0.80$ of the split-half ceiling \citep{srivatsan2020}, and separately transduced replicates of a genetic screen in THP-1 cells $0.89$ \citep{papalexi2021}.

\paragraph{A second screen in the same laboratory loses as much, and more if more is changed.} One laboratory measured the same perturbations in two K562 screens, an essential-gene screen harvested at day 6 and a genome-wide screen at day 8 \citep{replogle2022}. The second screen reaches $0.82$ of the split-half ceiling on all shared targets, and $0.75$--$0.82$ on the subsets of targets used below, where we name the subset each time. In iPSCs a second screen reaches $0.79$ \citep{feng2026}. An earlier experiment of the same laboratory, with another vector, guides and chemistry \citep{adamson2016}, reaches $0.57$--$0.64$ of the split-half ceilings of these two screens.

\paragraph{Another laboratory loses more than half.} A K562 screen from another laboratory \citep{bradu2026} reaches $0.36$ of the split-half ceiling, and an iPSC screen from another laboratory $0.43$ \citep{nourreddine2024}. A pair of chemical screens from two laboratories, which also differ in platform and dose, reaches $0.16$ (\cref{app:ceilings}).

\paragraph{A pair between levels.} The replicate plates of Tahoe-100M repeat the same drug--dose conditions in separate wells \citep{zhang2026tahoe}. Its authors describe plate 14 as a biological replicate of plate 6 and do not state whether the two plates were processed in one run, so the pair, which reaches $0.59$, cannot be assigned to a level; we use it in \cref{sec:sources} to measure what a prediction gains from sharing a plate with the test data, which needs a repeat but not its level. Pairs that change the donor or the guide RNA are in \cref{app:ceilings}; in primary cells each transduced cell grows into a clone, and clones shared between random halves raise the split-half ceiling itself \citep{huang2026clone}.

\subsection{More cells do not recover the loss}
\label{sec:depth}

If the part of the split-half ceiling a repeat does not reach were sampling noise, it would shrink as more cells are sequenced. We split each measurement into eight random parts of cells and compute \cref{eq:rho} at an eighth, a quarter and half of the cells (\cref{fig:ladder}e; per perturbation in \cref{fig:cells}). Between the two K562 screens of one laboratory, the raw agreement between the screens rises from $0.11$ to $0.26$ as sampling noise falls, and $\rho$ stays at $0.80$--$0.81$. In the sci-Plex3 wells, the raw agreement rises from $0.06$ to $0.14$ and $\rho$ lies between $0.75$ and $0.79$, without rising. In the iPSC pair of one laboratory and in the two pairs across laboratories, $\rho$ likewise does not rise when the test data go from a quarter to half of their cells (\cref{app:ceilings}). More cells move the repeat toward $\rho$ of the ceiling, not toward the ceiling itself: the loss is a difference between experiments, in the genetic and in the chemical pair.

\subsection{The loss appears on every metric and for the most reliable perturbations}
\label{sec:metrics}

The loss appears on every correlation- and rank-based metric examined: Pearson and Spearman correlation, overlap of the 100 most changed genes, agreement in sign over those genes, and whether a response is closer to its own perturbation than to the others (discrimination) (\citealp{celleval2026,goodarzi2026}; \cref{fig:ladder}g). Not all of them are correlations, so we compare raw scores at equal half depth, as a fraction of the half-to-half score: the second K562 screen and the sci-Plex3 replicate well keep about two-thirds or more on every metric, and the other laboratory's K562 screen a quarter to a third. These raw fractions are not corrected for the sampling noise of the repeat, so they are not $\rho$.

\label{sec:strata}The loss is smaller for perturbations that are measured more reliably, and remains for the most reliable. We rank K562 perturbations by how well random halves agree in one group of sequencing lanes of the day-8 screen, and compute the fraction between the other lanes and the day-6 screen, so that the ranking shares no cells with the estimate. The fraction is $0.69$, $0.80$ and $0.86$ in the least, middle and most reliable thirds, and $0.88$ ($0.87$--$0.89$) in the most reliable tenth (\cref{fig:ladder}f; \cref{app:ceilings}); across laboratories it rises from $0.27$ to $0.41$. Filtering for reliably measured perturbations, as proposed to make benchmarks more reliable \citep{wang2026reliable}, therefore narrows the gap to a repeat but does not close it.

\paragraph{Mean squared error.} On this metric models ``cannot beat the mean'', the baseline that predicts for every perturbation the mean response over the others. A real repeat does no better when scored the same way: with one half of the cells of the K562 day-6 screen as the test data, the day-8 screen has a lower error than the mean baseline for only $13\%$ of the perturbations. The reason is that $59\%$ of the mean baseline's error is sampling noise in that half of the test data, which no prediction can remove. With the sampling noise of both measurements removed, the second screen removes $0.66$ ($0.64$--$0.67$) of the mean baseline's error (\cref{app:mse}).

\begin{figure*}[t]
  \centering
  \BeginAccSupp{method=escape,Alt={Three panels. Panels a and b are scatter plots for Tahoe-100M with plate 6 as test data, one point per cell line and condition: the score of a prediction from the other plate against its score from the test plate. For the rebuilt Rhaister prediction nearly all points lie below equality, slope 0.60; for retrained STATE, slope 0.51. Panel c compares published scores with our rescoring as fractions of the split-half ceiling: Rhaister 1.13 published and 0.64 rebuilt from the other plate; STATE 1.05 published and 0.63 for the released predictions rescored.}}\includegraphics[width=\textwidth]{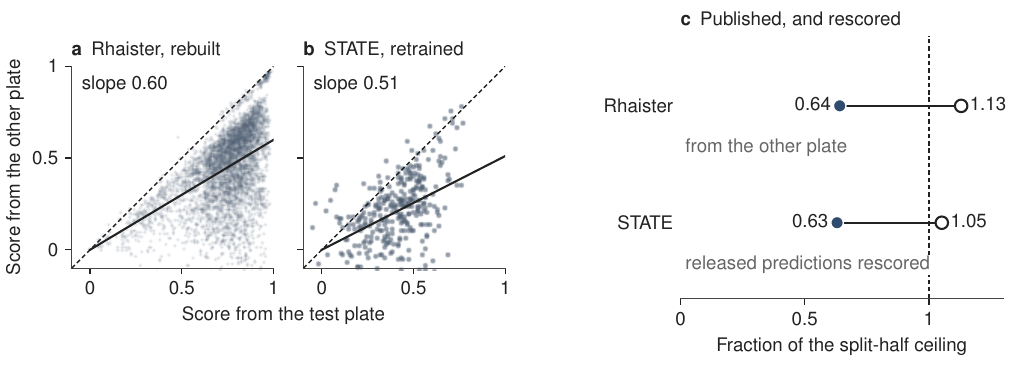}\EndAccSupp{}
  \caption{\textbf{A prediction scores lower when its sources move away from the test data, and two published scores above the split-half ceiling come to about three-fifths of it when rescored.} (a, b) Tahoe-100M, plate 6 as the test data, one point per cell line--condition unit: the score of a prediction built or trained from the test plate against the score of the same prediction from the other plate. (a) Rhaister's few-shot prediction rebuilt in our pipeline; the horizontal axis uses the other half of the test plate's cells, which shares no cell or control cell with the test data. (b) STATE retrained on one plate. Dashed: equality. Solid: ratio of the mean scores over units ($0.60$ in a; the pooled scores of the text give $0.58$). Plate 14 as the test data: \cref{fig:sourceall}. (c) Scores as published, as fractions of the half-sample reference of \citet{svensson2026} (open), and the same models rescored by us (filled): Rhaister rebuilt from the other plate, and the released STATE predictions rescored.}
  \label{fig:source}
\end{figure*}

\section{A prediction is at the level of its sources}
\label{sec:consequences}

The sources of a prediction are the measurements it is built or trained from. If they come from the test data's own run, the prediction shares that run's effects with the test data, and its score belongs to the same-run level, whether the split-half ceiling is taken at half or at full depth.

\subsection{Moving the sources to a repeat costs what the repeat loses}
\label{sec:sources}

A prediction rebuilt from a repeat keeps the fraction of its score that the repeat itself keeps. In the common benchmark, a model predicts perturbations held out from one screen from the other perturbations of the same screen, so its sources share the run with the test data. To measure what this contributes, we build the same prediction twice, from the test data's run and from a repeat, and compare the two scores. If run-specific effects did not reach the prediction, the two scores would be equal. If they do, the prediction built from the repeat scores lower, and we find that it keeps about the fraction $\rho$ of its score, the fraction that the repeat itself reaches.

\paragraph{A genetic screen.} The test data are the K562 day-6 screen and the repeat is the day-8 screen. We predict each held-out target as the mean response of its protein-complex partners \citep{tsitsiklis2023}, taken from the other half of the test data's run or from a half of the day-8 screen, so that neither shares cells with the test data. Moved to the second screen, the prediction keeps $0.80$ of its score, where $\rho = 0.78$ on these targets, and the result is the same with the two screens exchanged; a ridge regression from complex and pathway membership behaves the same way (\cref{app:sources}).

\paragraph{A chemical screen.} Following the design of a companion study \citep{huang2026well}, we rebuild in our pipeline the prediction of Rhaister \citep{svensson2026}. It predicts a cell line's response to a drug from the drug's mean response in the other cell lines, plus the cell line's own responses to the other panel drugs, weighted by a ridge regression fitted on the other cell lines. In Tahoe-100M each well holds all 50 cell lines, so on one plate the other cell lines' responses to a drug come from the same well as the test data. We build it from plate 6 of Tahoe-100M, the test data, or from plate 14, the replicate plate, and score it against plate 6 (\cref{fig:source}a). Built from plate 6, with all of its cells but never the cell line's own response to the predicted drug, it scores $1.10$ of the split-half ceiling. Built from the replicate plate, it scores $0.64$: it keeps $0.58$ of its score, where $\rho = 0.59$. Built from the other half of plate 6, which shares no cells or control cells with the test data, it still scores $1.07$, so the gain comes from sharing the plate, and with it the well, not from shared cells or controls. The same holds in the other direction: with plate 14 as the test data, the prediction built from plate 6 keeps $0.59$ of the score of the one built from plate 14. A deep model behaves the same way: STATE \citep{adduri2026} retrained on one plate reaches $0.48$--$0.49$ of the split-half ceiling of that plate and $0.25$--$0.30$ of the other (\cref{fig:source}b, \cref{app:state}).

A prediction built from the test data's run thus shares run-specific effects with it, as a replicate well does, and its score is to be compared with the same-run level.

\subsection{Published scores, read by level}
\label{sec:published}

\begin{table}[t]
\caption{\textbf{Published comparisons with the split-half ceiling, by the level of the model's sources.} Sources: where the model's training data come from relative to the test data, as stated in each paper. All of these ceilings are computed from random halves of one run (pseudoreplicates).}
\label{tab:published}
\centering
\footnotesize
\setlength{\tabcolsep}{2.5pt}
\begin{tabular}{@{}p{0.34\columnwidth}p{0.38\columnwidth}p{0.24\columnwidth}@{}}
\toprule
Paper & Reported & Sources \\
\midrule
\citet{wenkel2026} & near split-half & same screen \\
\citet{svensson2026} & on par with half-sample & same screen \\
\citet{cole2026} & at or above its bootstrap ceiling & same screens \\
\citet{mejia2026,miller2026} & duplicate $\approx$ mean baseline & same screen \\
\citet{arc2026wrapup} & scores scaled from mean baseline to ceiling & other laboratories \\
\bottomrule
\end{tabular}
\end{table}

Claims that a model reaches the split-half ceiling come from tasks whose sources share the run with the test data, scored against controls of the same batch or plate (\cref{tab:published}; \citealp{wenkel2026,svensson2026}). By \cref{sec:sources}, such models are at the same-run level: their scores support predicting conditions missing from a run already made, not predicting the laboratory's next screen. Two published scores show the size of the difference (\cref{fig:source}c).

\paragraph{A chemical screen.} On Tahoe-100M, Rhaister scores $0.87$ against a half-sample reference of $0.77$, that is $1.13$ of it, and STATE $0.81$, or $1.05$ \citep{svensson2026}. In this task the responses of the predicted cell line to the other panel drugs are seen in training, and each plate's responses are measured against that plate's controls, so a prediction can share the plate with the test data; by \cref{sec:sources}, sharing the plate accounts for two-fifths of the rebuilt Rhaister's score. The released STATE predictions, scored in our pipeline on the drug--doses of its held-out cell lines that both plates measured, reach $0.63$ ($0.61$--$0.65$) of the split-half ceiling, about what a replicate plate reaches on the same conditions ($0.58$) and not the published $1.05$ (\cref{app:state}). The difference from the published score is one of pipeline: its authors' pipeline differs from ours in the genes and in the vehicle reference. It is not a move of the model's sources: the released model was trained on both plates, so its sources cannot be moved, and to move them we retrain it in \cref{sec:sources}.

\paragraph{A genetic screen.} We score the released TxPert checkpoints \citep{wenkel2026} on the 247 perturbations of their K562 test split that both screens of one laboratory measure. TxPert agrees less with the true response of the day-8 screen than with that of the day-6 screen it was trained on: it shares run-specific effects with its training screen (\cref{app:carry}), and GEARS \citep{roohani2024} behaves likewise. TxPert's authors compare it with the agreement of two halves of the cells. The released checkpoint reaches $0.83$ of that agreement, and $0.61$ of the split-half ceiling at the full depth of the test data. Choosing the level changes how close a model is said to be to its ceiling, not the order of the models (\cref{app:carry}).

\paragraph{A challenge across laboratories.} The Virtual Cell Challenge predicts responses from screens in other laboratories, the reproducibility level, yet scales scores by the split-half ceiling \citep{arc2026wrapup}, of which a repeat in another laboratory reaches about two-fifths or less in the pairs examined here. Its reference is one that a repeat at its own level does not reach. The fraction that a repeat reaches also differs between datasets, so the same normalized score stands at a different distance from what a repeat achieves in each cell type, and an average over cell types mixes these scales; in the example of \cref{app:sources}, a baseline that copies each response from K562 looks ten times further from the ceiling in T cells than in iPSCs when both are scored against the split-half ceiling, and about twice as far when each is scored against the repeat its claim needs.

\section{The ceiling for a claim is the repeat that claim needs}
\label{sec:rules}

\begin{table}[t]
\caption{\textbf{Which repeat a claim is compared with.} $\rho$: fraction of the split-half ceiling the repeat reaches, on the named pairs; the ceiling is $\rho\,C_{\mathrm{split}}$ (\cref{eq:parity}). The values are examples: estimate $\rho$ from one's own repeat where one exists.}
\label{tab:claims}
\centering
\footnotesize
\setlength{\tabcolsep}{2.5pt}
\begin{tabular}{@{}p{0.27\columnwidth}p{0.36\columnwidth}p{0.33\columnwidth}@{}}
\toprule
Claim & Compare with & Fraction of the split-half ceiling \\
\midrule
Predicts conditions missing from a run & cells grown separately in the same run & $0.80$--$0.89$ (sci-Plex3, THP-1) \\
Predicts the next screen & second screen, same lab & $0.79$--$0.82$ (K562, iPSC); $0.57$--$0.64$ if the vector and chemistry changed \\
Predicts a screen in another laboratory & screen in another lab & $0.36$--$0.43$ (K562, iPSC); $0.16$ (chemical; platform and dose also changed) \\
None & random halves or lanes of one culture & $1$ \\
\bottomrule
\end{tabular}
\end{table}

\paragraph{State the level the claim needs.} Each claim has its repeat (\cref{tab:claims}), and a prediction that matches that repeat's agreement with the test data has reached parity with it. The level says which repeat a score is compared with; what is held out, a perturbation, a compound or a cell context, is a separate choice. Pseudoreplicates correspond to none of them: a score at the split-half ceiling is above parity with a repeat in the same run, and supports the first claim only.

\paragraph{Estimate the ceiling from a repeat.} With any pair of measurements of the same perturbations, \cref{eq:rho} gives the fraction of the split-half ceiling the repeat reaches, and $\rho\,C_{\mathrm{split}}$ the ceiling at the test data's depth; a standalone implementation that needs only the halves of the two measurements will be released with the code. Where no repeat exists, the values in \cref{tab:claims} show roughly where the ceiling of a level lies; they are a reason to measure a repeat, not constants with which to rescale scores from another assay. Where perturbations have several guide RNAs, halves split by guide come from separately transduced cells and share no clone, but they still share the run, so they bound a real repeat from above (\cref{tab:ceilings}).

\paragraph{Keep the prediction's sources apart from the test data.} The repeat used as a ceiling, and the data from which a prediction is made, should share no experimental unit with the test data over which the model is meant to generalize: a prediction built from the test data's own run gains what the run shares (\cref{sec:sources}). Where a repeat exists, the direct test is to build the prediction from the repeat as well and compare the two scores.

\section{Discussion}
\label{sec:discussion}

\paragraph{Limits.} Each level rests on one to three pairs of measurements, and each pair changes several conditions at once (\cref{tab:pairs}), so the loss is that of a stated set of conditions and the values in \cref{tab:claims} are estimates from the pairs available. The same run and the same laboratory lose about the same and are measured in different datasets, so the pairs do not separate these two levels. Another laboratory changes laboratory together with chemistry, construct, cell stock and filtering, and in the chemical pair with platform and dose. The two K562 screens of one laboratory also differ in time point; if that accounts for part of their loss, $0.82$ is a lower bound for a repeat at one time point, although the sci-Plex3 wells, harvested at one time, lose as much. The published scores in \cref{sec:published} come from their authors' pipelines, on other genes and depths; we rebuild Rhaister in ours, rescore the released STATE predictions and retrain STATE on one plate each, with one training run per plate and an eighth of the released schedule.

\paragraph{Related work.} The noise ceiling of neuroscience is estimated from repeats within one recording, as the square root of the reliability for a noise-free model \citep{schoppe2016,lagecastellanos2019}, and its estimators are biased when responses are heterogeneous \citep{maier2026noise}; here the ceiling is compared across stated conditions of repetition. In computer vision, a test set collected anew by the same protocol revealed a gap that the original test set could not \citep{recht2019}, errors in test labels can change benchmark rankings \citep{northcutt2021}, and dependent training and test samples count as leakage unless the claim shares the dependence \citep{kapoor2023}. For perturbation screens, \citet{nadig2025} correct the correlation between the K562 genome-wide and essential-gene screens for sampling variance, as \cref{eq:rho} does. Their median over perturbations is $0.90$, where our estimate for the same pair, a ratio of means over perturbations, is $0.82$; they read it as high replicability, and we read the remaining gap as the ceiling for a model that claims to predict that screen. \citet{vinastorne2025} show that responses shared by all perturbations of a screen inflate common metrics; centring removes that shared response, and \cref{sec:sources} shows that a prediction built from the test data's run still gains after it. \citet{mejia2026} and \citet{miller2026} use the technical duplicate to calibrate metrics, and \citet{wang2026reliable} correct model scores for split-half reliability and select reliable perturbations. For chemical screens, \citet{liu2026bison} already refer predictions of differences between drugs to repeats of the same condition on other plates, and note that this is ``agreement relative to another noisy measurement, rather than a hard prediction ceiling''; \cref{eq:rho} removes that noise, and the levels say which repeat a claim needs. Three companion studies examine single sources of inflation: shared clones in pooled screens of primary cells \citep{huang2026clone}; cell lines that share a well of Tahoe-100M, where models lose much of their score when they are scored against a replicate well or take their input from it \citep{huang2026well}, the design that the source swap of \cref{sec:sources} follows and places among the levels; and cells that escape knockdown \citep{huang2026escape}.

\paragraph{Beyond perturbation screens.} Any benchmark whose ceiling is computed from its own data, such as a split-half noise ceiling, agreement between annotators, or a Bayes error estimated from soft labels \citep{ishida2023}, measures how well the data repeat under the conditions they share, not how well the experiment or collection that produced them reproduces. A model that reaches such a ceiling has matched the data under those conditions; whether it would match a new collection is a separate measurement \citep{recht2019}.

\section*{Impact Statement}
This paper concerns how predictions of cellular responses are compared with experiments. Ceilings that overstate what a repeated experiment reaches can make models appear further from the experiment than they are, and ceilings computed between non-independent measurements can make them appear closer; both affect which models are pursued. A graded ceiling could also be misused to choose, after the fact, the level on which a model looks best; the rule we propose fixes the level by the claim before any score is computed. All data analysed are public and de-identified.

\section*{AI Disclosure Statement}
Generative AI assistants (large language models) were used substantively throughout this work: to search and summarize the literature, to propose analyses and controls, to write and run the analysis code, to make the figures and tables, and to draft and edit the text. The author directed the work, decided which analyses to run and report, and checked the outputs; every figure and table is generated from the released result files by the released code. The author takes full responsibility for the content.

\bibliography{refs}
\bibliographystyle{icml2027}

\newpage
\appendix

\section{Data and processing}
\label{app:data}
\textbf{Processing.} Responses are on $\log(1+\mathrm{CP10K})$ (counts per 10{,}000), centred over the perturbations common to the measurements compared (\cref{sec:metrics} reports the uncentred check), with a perturbed gene's own entry set to zero. Where halves by guide RNA exist, which share no clone, we take the reliabilities from them and report the agreement of the repeat at the test data's depth, $r_{AB}\sqrt{R_A/R_B}$, with $r_{AB}$ the full-depth correlation and $R_A$, $R_B$ the full-depth reliabilities from halves by guide, as a fraction of $C_{\mathrm{split}}$.
\textbf{K562.} Day-6 essential-gene and day-8 genome-wide CRISPRi Perturb-seq screens \citep{replogle2022}; pseudobulk counts per perturbation and random half of cells; responses as $\log(1+\mathrm{CP10K})$ of the pooled counts; readout genes with mean $\log(1+\mathrm{CP10K}) \ge 0.1$ over the day-8 screen. 94\% of genes in the day-6 library have a single guide pair, so halves by guide are not available in K562.
\textbf{K562, another laboratory.} Genome-wide CRISPRi VIPerturb-seq screen in K562 cells \citep{bradu2026}, Seurat object of perturbations passing the authors' filter (Zenodo 18460279, \texttt{genome\_wide\_filtered.rds}); control cells labelled \texttt{NO-TARGET}; random halves by a hash of the cell barcode; perturbations with at least 20 cells; processed as the other K562 screens. In the three-screen comparison, readout genes are those of all three screens expressed in the day-8 screen.
\textbf{Chemical screen.} Tahoe-100M \citep{zhang2026tahoe}: plates 6 and 14, which repeat the same drug-dose conditions in separate wells; two random halves of the cells of each well; responses as mean $\log(1+\mathrm{CP10K})$ minus the same line's same-plate DMSO mean in the same half; readout genes with DMSO mean $\ge 0.1$ on plate 6; responses centred over the 93 shared conditions within each cell line.
\textbf{sci-Plex3.} \citet{srivatsan2020}, GEO GSM4150378: A549, K562 and MCF7 cells, 188 compounds at four doses for 24 hours, each condition in two replicate wells (\texttt{replicate} rep1 and rep2 in the cell metadata) within one experiment; random halves by a hash of the cell name; responses as $\log(1+\mathrm{CP10K})$ of pooled counts minus the same lines vehicle cells in the same replicate and half; readout genes with vehicle $\log(1+\mathrm{CP10K}) \ge 0.1$; centred over conditions within each line; bootstrap over compounds.
\textbf{Depth.} Each K562 screen of the same laboratory, and each sci-Plex3 well, split into eight random parts by a hash of the cell barcode; an eighth compares single parts, a quarter pairs of parts and a half the even with the odd parts; units with at least 10 cells in every part (924 K562 perturbations, 1{,}112 sci-Plex3 units). On the larger sets of units with at least 10 cells in every quarter (1{,}727 and 2{,}127), $\rho$ at a quarter and at half of the cells is $0.81$ and $0.82$ in K562 and $0.80$ and $0.79$ in sci-Plex3.

\textbf{Lanes.} The K562 day-8 screen \citep{replogle2022} split by 10x lane (\texttt{gem\_group}; 267 lanes, odd against even in sorted order), and each lane group into random halves of cells; library size from the authors' \texttt{UMI\_count}; the day-6 screen's random halves on the same perturbations and readout genes give the comparison between screens.

\textbf{Sources of a prediction.} Held-out targets of the day-6 screen, predicted from either the other random half of the day-6 cells or a random half of the day-8 screen, so that both sources are at half depth and share no cells with the test data. Complex mean: CORUM partners \citep{tsitsiklis2023}, weighted by $1/(|C|-1)$ over the complexes $C$ shared, restricted to partners measured in both screens. Ridge regression: features are membership in CORUM complexes and Reactome pathways of at most 500 genes \citep{milacic2024}, scaled by $1/\sqrt{|C|}$; trained on the targets measured in both screens with leave-one-target-out predictions, the penalty chosen by leave-one-out error for each source. Intervals by bootstrap over complexes.
\textbf{Which models we rescore.} We rescore a model when its test data have a real repeat among the pairs of \cref{tab:pairs} and its predictions, a checkpoint or its training code are public. From the comparisons of \cref{tab:published} these are TxPert (released checkpoints), STATE (released predictions and training code) and Rhaister (rebuilt in our pipeline); we add GEARS as a widely used model, and the complex mean and the ridge regression as simple baselines whose source screen we can choose. The other comparisons of \cref{tab:published} are read from their papers and not rescored.
\textbf{GEARS.} We trained GEARS (\texttt{cell-gears} 0.1.2; default settings: hidden size 64, 15 epochs, batch size 32) on the day-6 K562 screen, on 5{,}000 genes and at most 100 cells per perturbation, with its own gene-ontology graph or with a graph that adds DepMap. Three random splits of the perturbed genes (about 1{,}580 for training, 200 for validation and 200 for testing), three training runs per split; no cell of a test perturbation enters training. Predictions are averaged over the three runs and centred over the split's test genes; the 444 scored genes are the test genes of the three splits that both screens measure.
\textbf{iPSCs.} Targeted and genome-wide CRISPRi screens of \citet{feng2026} from the published UMI counts; cells assigned to a guide; random half by a hash of the cell barcode; halves by guide from the odd and the even ranks of the guides within each target; responses as $\log(1+\mathrm{CP10K})$ of the pooled counts, computed within each line against that line's non-targeting cells and averaged over lines weighted by cells. KOLF2.1J screen of \citet{nourreddine2024}: the published file of strong perturbations (at least 10 differentially expressed genes), from which cells resembling non-targeting cells were removed by a Mixscape-like classifier; responses as $\log(1+\mathrm{CP10K})$ of the pooled counts, as for the other screens, centred within each target's batch (the mean over cells of $\log(1+\mathrm{CP10K})$ gives $\rho = 0.47$ instead of $0.49$); targets with a single guide are assigned to guide halves at random.
\textbf{CD4$^{+}$ T cells.} Genome-scale CRISPRi in four donors at rest and 48 hours after stimulation \citep{zhu2026}; per-donor aggregates by odd and even guides and by random half; responses as the mean over cells of $\log(1+\mathrm{CP10K})$; files aligned by gene name; donors 1 and 2 at rest were processed in one batch and donors 3 and 4 in another, and all four in one batch after stimulation.

\section{Checks of the estimator}
\label{app:sim}
\textbf{Simulation with known true responses.} Each of 600 perturbations has a true response over 2{,}000 genes, with an effect size drawn from a log-normal distribution; each measurement adds a run effect independent between measurements, with standard deviation $0$, $0.25$, $0.5$ or $1$ times the response, so the true correlation between the measurements' responses is $1$, $0.94$, $0.80$ or $0.50$; cells add noise, with 20 to 200 cells per perturbation and three noise levels that give half-to-half correlations from $0.3$ to $0.86$; the repeat has the same depth as the test data or $0.3$ of it. Over the 24 settings, \cref{eq:rho} recovers the true correlation within $0.010$, and at equal depth recovers the fraction of the true full-depth ceiling that the repeat reaches within $0.002$. The full-depth ceiling itself, $C_{\mathrm{split}}$ from the mean half-to-half correlation, exceeds the true full-depth ceiling by $1\%$ to $10\%$ when perturbations differ in depth and effect size, because the Spearman--Brown conversion is applied to a mean of heterogeneous reliabilities; this affects absolute ceilings, not $\rho$. Code: \texttt{code/sim\_estimator.py}.

\textbf{True correlation that varies with strength.} In the data the true correlation varies with the strength of the perturbation (\cref{sec:strata}), and strong perturbations are the more reliable ones. \Cref{eq:rho} is a ratio of means, so it weights perturbations by the geometric mean of their reliabilities. We repeated the simulation with the true correlation of a perturbation depending on its effect size in the three forms found in the data: rising from $0.48$ to $0.69$ with strength, constant at $0.81$, and lowest ($0.55$) in the middle, over three noise levels and two relative depths (18 settings). The estimate is within $0.010$ of the unweighted mean of $\rho_i$ when it is constant or lowest in the middle, and $0.008$ to $0.033$ above it when it rises, where it equals the reliability-weighted mean to within $0.007$; the fraction of the true full-depth ceiling that a repeat reaches is recovered within $0.009$ in all forms, and $\rho\,C_{\mathrm{split}}$ is within $0.037$ of the agreement of a repeat at the test data's depth. Code: \texttt{code/sim\_hetero.py}.

\textbf{Mismatched reliability.} A ratio of means is also lowered when the two measurements are reliable for different perturbations: with identical true responses it equals the mean of $\sqrt{r_{Ai} r_{Bi}}$ over the square root of the product of the means of $r_{Ai}$ and $r_{Bi}$, the reliabilities of perturbation $i$ in the two measurements, which is below $1$ unless the two profiles are proportional. Two checks on the K562 pair, on the 924 perturbations with at least 10 cells in each of eight random parts of both screens. First, we rank perturbations by the half-to-half correlation of each screen in four of the parts, cut them into $5 \times 5$ bins, and estimate $\rho$ within each bin from the other four parts; within a bin the profiles are close to proportional. The binned estimate is $0.82$ ($0.81$--$0.83$) against $0.80$ ($0.79$--$0.82$) pooled, a difference of $0.015$ ($0.005$--$0.026$). Second, within one screen we take four parts as one measurement and four as another, so that the true responses are identical, and give the perturbations with an above-median ratio of cell numbers between the two real screens twice the cells in the first measurement and half in the second, and the others the reverse, a fourfold swing where the real ratio spans fivefold between its 5th and 95th percentiles. At matched depth the estimate is $1.00$ in both screens; mismatched, it is $0.98$ ($0.98$--$0.99$) in the day-6 and $0.97$ ($0.96$--$0.97$) in the day-8 screen. Code: \texttt{code/a100/rel\_mismatch.py}.

\section{The bound for a noise-free prediction}
\label{app:bound}

\begin{figure}[h]
  \centering
  \BeginAccSupp{method=escape,Alt={Schematic. The x axis is the fraction of the split-half ceiling that a repeat reaches; the y axis is a prediction score as a fraction of that ceiling. A solid straight line, parity, rises from 0 to 1. A dashed curve, the bound, lies above it and crosses the ceiling at one half. Scores above the dashed curve indicate conditions shared with the test data.}}\includegraphics[width=\columnwidth]{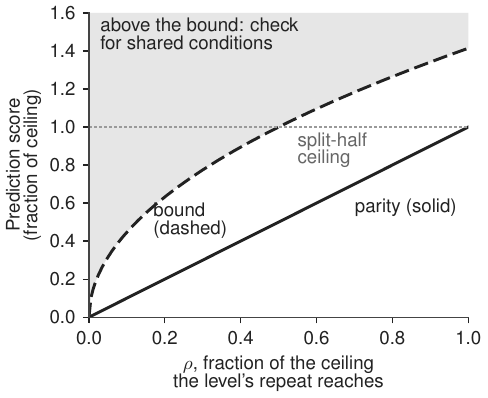}\EndAccSupp{}
  \caption{\textbf{A noise-free prediction can score above the split-half ceiling; a score above the bound is the signal to check for shared conditions.} Scores as fractions of the split-half ceiling, for a split-half ceiling of $C_{\mathrm{split}} = 0.5$. A repeat that reaches a fraction $\rho$ of the split-half ceiling sets parity (solid line); a noise-free prediction of what the level's measurements share reaches at most the bound (dashed line). Shaded: above the bound.}
  \label{fig:levels}
\end{figure}

A prediction has no sampling noise of its own, so it can score above parity without sharing run-specific effects with the test data. Write the true response of each measurement of a level as a part common to the level's repeats plus a part of its own. If the common part holds the same fraction of the variance in the two measurements, that fraction equals the correlation $\rho$ of their true responses (\cref{eq:rho}). A noise-free prediction of the common part then correlates $\sqrt{\rho}$ with the true response of the test data, and the sampling noise of the test data lowers this by the factor $\sqrt{C_{\mathrm{split}}}$, the correlation of the measured with the true response. Such a prediction therefore scores at most
\begin{equation}
a_{\mathrm{bound}} = \sqrt{\rho\,C_{\mathrm{split}}},
\label{eq:levels}
\end{equation}
the noise ceiling of neuroscience \citep{schoppe2016,maier2026noise}; \cref{fig:levels} shows it beside parity. A score above the bound is a reason to look for something the prediction shares with the test data that the level's repeats do not. The bound assumes that the common part holds the same fraction of the variance in both measurements. Two measurements give only one correlation, the geometric mean of the two fractions, so the assumption cannot be tested on a pair. Three or more repeats of one level give one correlation per pair, $\rho_{pq} = \lambda_p \lambda_q$, from which the loading $\lambda_p$ of each measurement follows; $\lambda_p^2$ is the fraction of its variance that is common, and the bound for test data $p$ is $\lambda_p\sqrt{C_{\mathrm{split}}}$, which is \cref{eq:levels} when the loadings are equal. We test this where three repeats exist; each heading below says whether the loadings were equal.

\textbf{Replicates within a run: equal.} Three separately transduced THP-1 replicates \citep{papalexi2021}, 24 targets, responses against the same replicate's non-targeting cells and centred over targets: $\rho = 0.87$, $0.87$ and $0.93$ for the three pairs; loadings $0.90$, $0.96$ and $0.97$. For pairs with the first replicate, the bound differs from its equal-loading value by at most $4\%$. A mismatched target keeps $\rho = 0.23$, because most targets act through one pathway. Uncentred, $\rho$ averages $0.82$.

\textbf{Donors on one compound panel: equal.} Peripheral blood mononuclear cells of three donors treated for 24 h with the same compound panel (140 compounds scored) and a DMSO vehicle, four cell types \citep{szalata2024}; 494 (compound, cell type) units with at least 10 cells in each half in every donor, 7{,}950 genes, responses against the same donor's vehicle cells of the same cell type, centred over units within cell type. $\rho = 0.50$, $0.51$ and $0.46$ for the three pairs (mean $0.49$, $0.44$--$0.54$); loadings $0.74$, $0.67$ and $0.69$. T cells alone: $0.48$ ($0.43$--$0.53$); against vehicle without centring, $0.51$ ($0.45$--$0.56$). Mismatched compounds keep $0.13$ ($0.03$ in T cells). Each donor was plated on its own plates, with the same layout.

\textbf{Three experiments of one laboratory: unequal.} The day-6 and day-8 K562 screens and the 2016 experiment \citep{adamson2016} share 45 targets (5{,}336 genes), centred over targets: $\rho = 0.78$ ($0.73$--$0.82$) between the two screens, $0.64$ and $0.57$ between each of them and the 2016 experiment. The loadings are $0.93$ (day 6), $0.84$ (day 8) and $0.68$ (2016, $0.63$--$0.73$): the older experiment shares less with the other two, so the bound for a pair that includes it should use its own fraction. Scored against control cells instead of centred, day 8 against 2016 gives $0.69$ ($0.64$--$0.73$); mismatched targets keep $0.20$ (centred) and $0.40$ (control), because the targets act on one program.

\textbf{Plates of Tahoe-100M: not measurable.} Adagrasib at $0.05\,\mu$M is the one condition on all 14 plates (16 wells), over 48 cell lines. Loadings of the wells on plates 1--12 lie between $0.69$ and $0.89$ (uncentred) or $0.46$ and $0.80$ (centred over cell lines), except one of the two wells on plate 7 ($0.41$ and $0.34$); plate 6 has $0.84$ ($0.83$--$0.86$) and $0.75$, and plate 14 $0.45$ ($0.43$--$0.48$) and $0.46$. The loadings of this one condition do not carry over to the 93 conditions that plates 6 and 14 share: they would give $\rho = 0.35$--$0.38$ between the two plates, where $0.59$ (centred) to $0.69$ (uncentred) is measured. No other condition is on three plates that include plate 6 or 14. On Tahoe-100M the bound therefore cannot be placed, and the comparisons of \cref{sec:sources} do not use it: they compare the same prediction built from two sources.

\section{Every pair of measurements}
\label{app:ceilings}
\begin{figure*}[h]
  \centering
  \BeginAccSupp{method=escape,Alt={Two aligned panels with one row per kind of repeat. Panel a marks whether the repeat shares the culture, the run and the laboratory with the test data: random halves and other sequencing lanes share all three; cells grown separately in the same run share run and laboratory; a second screen in the same laboratory shares only the laboratory; another laboratory shares none; for the Tahoe-100M replicate plate the run is not stated. Panel b is a dot plot of the fraction of the split-half ceiling each repeat reaches: lanes 1.00; same run 0.80 and 0.89; same laboratory 0.81, 0.79 and 0.57; another laboratory 0.36 and 0.43, and 0.16 for the chemical pair; Tahoe replicate plate 0.59; another guide 0.87 in iPSC and 0.16 in CD4 T cells; another donor 0.49 and 0.15.}}\includegraphics[width=\textwidth]{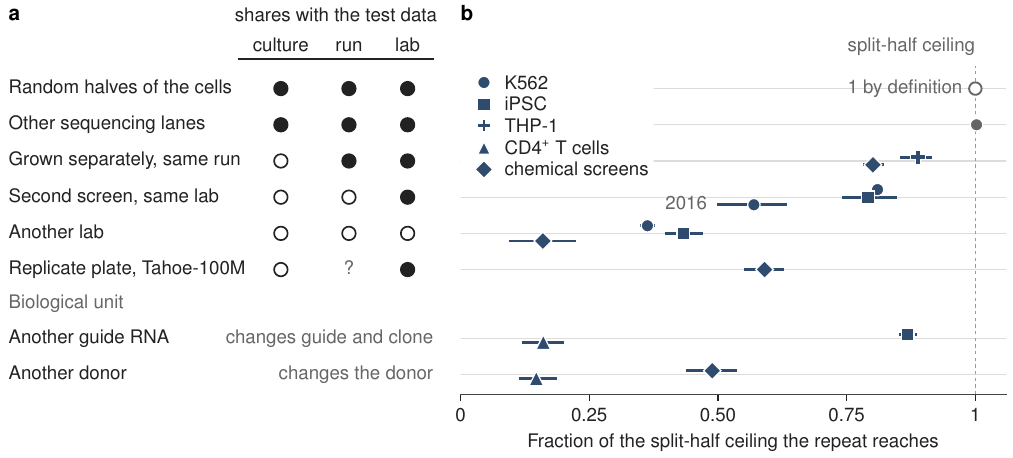}\EndAccSupp{}
  \caption{\textbf{The fewer conditions a repeat shares with the test data, the less of the split-half ceiling it reaches.} (a) What each kind of repeat shares with the test data: filled, shared; open, changed; ?, not stated by the dataset. (b) The fraction of the split-half ceiling the repeat reaches at the test data's depth, one marker per pair of measurements: grey, pseudoreplicates; blue, real repeats. Lanes of one culture show no loss; every repeat of separately grown cells falls short, in these pairs by about a fifth in the same run or laboratory and by more than half in another laboratory. In primary T cells another guide or donor reaches about a sixth, because clones inflate the split-half ceiling there. 2016: an earlier experiment of the same laboratory, with another vector and chemistry. Chemical screens: sci-Plex3 wells, Tahoe-100M plates, PBMC donors. Bars: 5th--95th percentiles over bootstrap resamples.}
  \label{fig:pairs}
\end{figure*}

\Cref{fig:pairs} shows every pair by level, and \cref{tab:ceilings} lists for each the split-half ceiling, the clone-free ceiling from halves by guide where they exist, the correlation $\rho$ between the true responses of test data and repeat (\cref{eq:rho}, random halves), and the fraction of the split-half ceiling that the repeat reaches at the test data's depth. In \cref{fig:ladder,fig:pairs}, the K562 pairs take the day-8 screen as the test data, on the 611 perturbations measured in all three screens; the iPSC pairs the targeted screen of \citet{feng2026}; Tahoe-100M plate 6; the K562 lanes compare odd with even 10x lanes of the day-8 screen; CD4$^{+}$ T cells are at rest, on expressed targets, as the mean over donor pairs.

\begin{table*}[t]
\caption{\textbf{Ceilings for each pair of measurements.} K562 rows with 611 perturbations: measured in all three screens. Tahoe: line--condition pairs. CD4: targets expressed in controls, mean over the 12 ordered donor pairs. THP-1, PBMC: mean over the three pairs, centred over targets or units; K562 2016: Adamson et al., 45 shared targets.}
\label{tab:ceilings}
\centering
\small
\begin{tabular}{@{}llrrrrr@{}}
\toprule
Test data & Repeat & Targets & $C_{\mathrm{split}}$ & $C_{\mathrm{guide}}$ & $\rho$ & Fraction \\
\midrule
K562 day 6 & K562 day 8 & 1{,}727 & 0.48 & -- & 0.82 & 0.82 \\
K562 day 8 & K562 day 6 & 1{,}727 & 0.47 & -- & 0.82 & 0.82 \\
K562 day 8 & K562 day 6 & 611 & 0.49 & -- & 0.81 & 0.81 \\
K562 day 8 & K562, another lab & 611 & 0.49 & -- & 0.36 & 0.36 \\
K562 day 6 & K562, another lab & 611 & 0.38 & -- & 0.33 & 0.33 \\
K562, another lab & K562 day 8 & 611 & 0.24 & -- & 0.36 & 0.36 \\
K562 day 8 & K562, another lab & 3{,}256 & 0.23 & -- & 0.25 & 0.25 \\
Tahoe plate 6 & plate 14 & 4{,}489 & 0.82 & -- & 0.59 & 0.59 \\
Tahoe plate 14 & plate 6 & 4{,}489 & 0.73 & -- & 0.59 & 0.59 \\
sci-Plex3 rep. 1 & rep. 2 (well) & 2{,}228 & 0.27 & -- & 0.80 & 0.80 \\
sci-Plex3 A549 & rep. 2 (well) & 743 & 0.36 & -- & 0.84 & 0.84 \\
sci-Plex3 K562 & rep. 2 (well) & 743 & 0.13 & -- & 0.82 & 0.82 \\
sci-Plex3 MCF7 & rep. 2 (well) & 742 & 0.32 & -- & 0.76 & 0.76 \\
iPSC targeted & iPSC genome-wide & 277 & 0.59 & 0.51 & 0.76 & 0.79 \\
iPSC genome-wide & iPSC targeted & 277 & 0.13 & 0.10 & 0.76 & 0.75 \\
iPSC targeted & KOLF2.1J & 114 & 0.56 & 0.48 & 0.49 & 0.43 \\
KOLF2.1J & iPSC targeted & 114 & 0.26 & 0.24 & 0.49 & 0.48 \\
CD4 donor, rest & another donor & 474 & 0.47 & 0.07 & -- & 0.15 \\
CD4 donor, stimulated & another donor & 511 & 0.47 & 0.06 & -- & 0.13 \\
K562 day 8, odd lanes & even lanes & 1{,}541 & 0.35 & -- & 1.00 & 1.00 \\
THP-1 replicate & other replicates (mean of 3 pairs) & 24 & 0.57 & -- & 0.89 & 0.89 \\
K562 2016 & K562 day 6 & 45 & 0.85 & -- & 0.64 & 0.64 \\
K562 2016 & K562 day 8 & 45 & 0.85 & -- & 0.57 & 0.57 \\
PBMC donor & other donors (mean of 3 pairs) & 494 & 0.58 & -- & 0.49 & 0.49 \\
PBMC donor, T cells & other donors (mean of 3 pairs) & 140 & 0.68 & -- & 0.48 & 0.48 \\
sci-Plex3 A549 & Tahoe-100M A549 & 78 & 0.51 & -- & 0.16 & 0.16 \\
Tahoe-100M A549 & sci-Plex3 A549 & 78 & 0.77 & -- & 0.16 & 0.16 \\
\bottomrule
\end{tabular}

\end{table*}

\textbf{Detail of the pairs.} In sci-Plex3, each of 188 compounds at four doses was applied to A549, K562 and MCF7 cells in two wells on separate plates within one experiment \citep{srivatsan2020}. In THP-1 cells, three separately transduced replicates of a screen were hashed and sequenced together \citep{papalexi2021}; on the 24 targets we score, a replicate reaches $0.89$ ($0.85$--$0.92$) of the split-half ceiling. The earlier experiment of the K562 laboratory \citep{adamson2016}, with another vector, guides and 10x chemistry, reaches $0.64$ ($0.58$--$0.68$) of the split-half ceiling of the day-6 screen and $0.57$ ($0.50$--$0.63$) of the day-8 screen, on the 45 targets all three share. In the iPSC pair across laboratories, the laboratory changes together with the cell line and the filtering of cells (\cref{app:data}). In Tahoe-100M, each well holds a pool of 50 cancer cell lines, and plate 14 repeats the drug--dose conditions of plate 6 in separate wells \citep{zhang2026tahoe}.

\textbf{Chemistry and filtering in the K562 pair across laboratories.} Scaling each readout gene to unit variance within each screen, which removes differences in gene sensitivity between the chemistries, raises the fraction of the split-half ceiling from $0.36$ to $0.40$ and the same-laboratory one from $0.81$ to $0.82$. The other laboratory's file keeps only perturbations that passed its quality filter; on all 3{,}256 perturbations shared with the day-8 screen, unfiltered on our side, the fraction is $0.25$, lower rather than higher.

\textbf{Another guide and another donor.} In primary T cells, the split-half ceiling itself is inflated by clones. Each transduced cell expands into a clone before the screen is read, so random halves share clones \citep{huang2026clone}. Halves split by guide RNA share no clone, and in T cells they reach only $0.16$ of the split-half ceiling, against $0.87$ in iPSCs. We therefore take their agreement as the clone-free reference. Another donor reaches $0.15$ of the split-half ceiling (\cref{fig:pairs}b), but about nine-tenths of the clone-free reference: changing donor loses little, and most of the gap lies in the ceiling. A donor change without clones, in a chemical screen, loses more: in peripheral blood mononuclear cells of three donors treated with the same compound panel \citep{szalata2024}, another donor reaches $0.49$ ($0.44$--$0.54$) of the split-half ceiling.

\textbf{Cell number in the other pairs.} For the iPSC pair of one laboratory and the two pairs across laboratories only the test data are available in random parts, so the test data are taken at a quarter and at half of their cells and the repeat stays at its random halves. For the K562 day-8 screen against the screen of \citet{bradu2026} (611 targets), $\rho = 0.37$ ($0.35$--$0.39$) at a quarter and $0.37$ ($0.35$--$0.38$) at half. For the targeted iPSC screen against the iPSC screen of the other laboratory (114 targets, random halves of pooled counts), $\rho = 0.47$ ($0.42$--$0.51$) and $0.48$ ($0.43$--$0.52$). For the targeted iPSC screen against the genome-wide screen of the same laboratory (384 targets, random halves, responses within a cell line and averaged over lines), $\rho = 0.76$ ($0.73$--$0.80$) and $0.75$ ($0.72$--$0.78$).

\textbf{A chemical pair across laboratories.} sci-Plex3 \citep{srivatsan2020} and Tahoe-100M \citep{zhang2026tahoe} come from different laboratories and share one cell line, A549, and 26 compounds (matched by name, salt forms merged). Both treat for 24 hours; sci-Plex3 profiles nuclei by sci-RNA-seq3 and Tahoe-100M whole cells of a pool of 50 lines, and their doses do not coincide, so each Tahoe-100M dose (50 nM, 500 nM, 5 \textmu M) is paired with the nearest sci-Plex3 dose, twofold higher (100 nM, 1 \textmu M, 10 \textmu M): 78 units. The two replicate wells of sci-Plex3 are pooled; responses are taken against the vehicle of the same half in sci-Plex3 and against the DMSO wells of the same plate and half in Tahoe-100M, and centred over the units that share a Tahoe-100M plate. The pair reaches $\rho = 0.16$ ($0.09$--$0.22$; bootstrap over compounds), and a unit paired with another compound of the same plate $0.00$. Centred over all units it is $0.12$, not centred $0.11$, and with sci-Plex3 at the next lower dose $0.08$. The agreement comes from the compounds with a strong response in both screens, the histone deacetylase inhibitors foremost; the pair changes more conditions than the genetic pairs across laboratories do.

\textbf{Centring.} We centre responses over perturbations, which removes the response shared by all perturbations of a screen \citep{vinastorne2025}; benchmarks score responses against control cells without centring them. Scored that way, $\rho$ stays within $0.02$ of its centred value for the sci-Plex3 well and for the second K562 screen. In iPSCs it falls, from $0.79$ to $0.54$ for the second screen and from $0.43$ to $0.31$ for the other laboratory, because the response shared by all perturbations differs between the screens. On Tahoe-100M it rises, from $0.59$ to $0.69$, because the response shared by all drugs on a plate is kept and counts as agreement. Centring thus never creates the loss; in iPSCs it hides part of it.

\begin{figure}[h]
  \centering
  \BeginAccSupp{method=escape,Alt={Line plot of the fraction of the split-half ceiling reached, by thirds of response size measured independently. The K562 same-lab pair stays flat near 0.81; the Tahoe plates rise from 0.48 to 0.69; the K562 other-lab pair rises from 0.31 to 0.40. All stay below the ceiling.}}\includegraphics[width=\columnwidth]{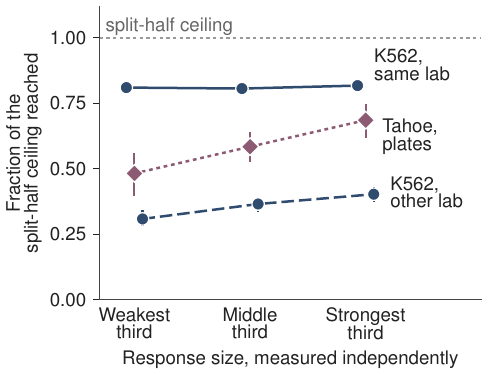}\EndAccSupp{}
  \caption{\textbf{Ranked by response size in an independent measurement, the fraction does not differ between thirds within a laboratory, and rises across plates and laboratories.} Ranked instead by reliability in independent cells of the same screen, a sharper measure of strength, it rises within a laboratory as well (\cref{sec:metrics}). Perturbations split into thirds by response size measured in an independent measurement (K562: the screen not in the pair; Tahoe: the same condition in the other cell lines). Bars: 5th--95th percentiles over bootstrap resamples.}
  \label{fig:strata}
\end{figure}

\textbf{Strength.} The K562 day-8 screen split into two groups of sequencing lanes gives two measurements of one culture. Ranking the 1{,}541 perturbations by the half-to-half correlation of one lane group, and computing $\rho$ between the other lane group and the day-6 screen within parts of that ranking (both assignments averaged), gives $0.69$ ($0.67$--$0.71$), $0.80$ ($0.79$--$0.81$) and $0.86$ ($0.85$--$0.87$) for thirds, and from $0.65$ to $0.88$ ($0.87$--$0.89$) for tenths; the ranking uses cells that enter neither side of the estimate. For the pair with another laboratory, ranked by the day-6 screen's half-to-half correlation, the thirds are $0.27$, $0.37$ and $0.41$. Ranked by the other laboratory's half-to-half correlation, which follows strength only loosely, the same-laboratory thirds are $0.79$, $0.81$ and $0.82$, nearly flat as in \cref{fig:strata} (\texttt{code/strength\_lane.py}).

\begin{figure}[h]
  \centering
  \BeginAccSupp{method=escape,Alt={Two scatter plots, one point per perturbation, of agreement with the repeat against agreement between random halves, at half of the cells, for the two K562 screens of one laboratory and for sci-Plex3 replicate wells. With more cells the points spread outward along a line below equality. Open circles mark the means at an eighth, a quarter and half of the cells; they lie on one line through the origin, with slope 0.80 to 0.81 in K562 and 0.75 to 0.79 in sci-Plex3.}}\includegraphics[width=\columnwidth]{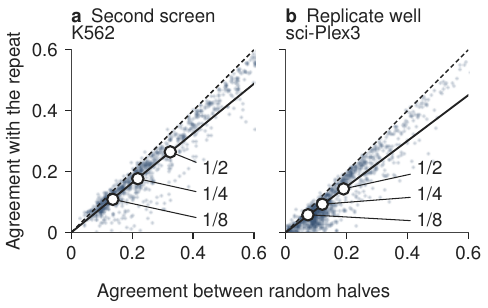}\EndAccSupp{}
  \caption{\textbf{With more cells, perturbations agree better with their random halves and with the repeat alike: the means move out along one line through the origin, not toward equality.} One point per perturbation (b: per cell line--condition unit) at half of the cells; axes as in \cref{fig:ladder}. Open circles: means over all units at an eighth, a quarter and half of the cells; the ratio of their coordinates is $\rho$. Dashed: equality. Solid: slope $\rho$ at half of the cells. (a) The two K562 screens of one laboratory, 924 perturbations. (b) sci-Plex3 replicate wells, 1{,}112 units.}
  \label{fig:cells}
\end{figure}

\section{A ceiling on mean squared error}
\label{app:mse}
\textbf{Estimator.} Per perturbation, with $\mathrm{msd}(x,y)$ the mean over readout genes of $(x-y)^2$ and responses against the same measurement's control cells, the sampling noise of a half is $s_A = \mathrm{msd}(A_1,A_2)/2$. The squared distance between the true responses of test data and repeat is the mean of $\mathrm{msd}(A_u,B_v)$ minus $s_A + s_B$; that of the test data from the mean baseline (the leave-one-out mean over its other perturbations) is the mean of $\mathrm{msd}(A_u, m)$ minus $s_A$. Their ratio, summed over perturbations, is the fraction of the mean baseline's error that a noise-free repeat leaves, and one minus it is the skill of the repeat against the baseline.

\textbf{Without a noise term.} The baseline $m_u$ of half $u$ is a mean over the other perturbations of that half; it has sampling noise of its own and shares that half's control cells with the test response. We therefore also estimate both distances without subtracting any noise term, from cross-products of the two halves, which share no cells, perturbed or control: the mean over genes of $(A_1 - m_1)(A_2 - m_2)$ for the baseline and of $[(A_1 - B_1)(A_2 - B_2) + (A_1 - B_2)(A_2 - B_1)]/2$ for the repeat. Every product pairs quantities from different halves, so the estimates are unbiased whatever the noise of the baseline and whatever it shares with the test response within a half (\texttt{code/a100/mse\_cross.py}).

\textbf{Results.} K562, day-6 screen as test data, day-8 screen as repeat, 1{,}727 perturbations: at half depth, random halves score $-0.17$ and the second screen $-0.28$ in skill against the mean baseline; without sampling noise, the second screen scores $0.66$ ($0.64$--$0.67$), and $0.66$ ($0.65$--$0.68$) by cross-products. As a check of the noise correction, at a quarter of the cells the raw skill of the second screen falls to $-0.53$, while its noise-free skill stays at $0.66$ ($0.64$--$0.67$). On Tahoe-100M (plate 6 against plate 14, mean baseline within each cell line), the noise-free skill is $0.24$ ($-0.12$--$0.48$), and $0.33$ ($0.05$--$0.52$) by cross-products.

\section{Sources of a prediction}
\label{app:sources}

\textbf{Ridge regression on the genetic screen.} A ridge regression from complex and pathway membership, trained on the same 1{,}614 K562 targets in either source, keeps $0.71$ ($0.67$--$0.73$) of its score when its training data move to the second screen, against $\rho = 0.75$ ($0.74$--$0.76$) on these targets. With the two screens exchanged, the day-8 screen as the test data and the day-6 screen as the repeat, the complex mean of \cref{sec:sources} keeps $0.84$ ($0.77$--$0.91$) of its score, where $\rho = 0.78$, and the ridge regression $0.79$ ($0.75$--$0.82$), where $\rho = 0.75$.

\begin{figure}[h]
  \centering
  \BeginAccSupp{method=escape,Alt={Four scatter plots, one point per cell line and condition, of the score of a prediction built or trained from the other plate against the score of the same prediction built or trained from the test plate. For the rebuilt Rhaister prediction, with plate 6 or plate 14 as test data, nearly all points lie below equality, with slopes 0.60 and 0.61. For STATE retrained on one plate, the points also lie mostly below equality, with slopes 0.51 and 0.63.}}\includegraphics[width=\columnwidth]{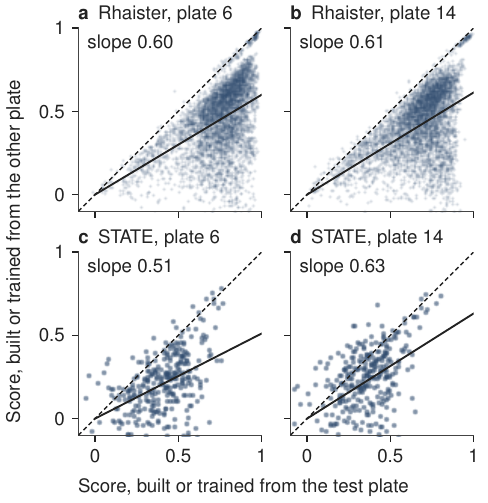}\EndAccSupp{}
  \caption{\textbf{Condition by condition, a prediction scores lower when it is built or trained from the other plate than from the test data's own plate, whichever plate is the test data.} Tahoe-100M, plates 6 and 14; each title names the model and the test plate; one point per cell line--condition unit; scores are correlations with a half of the test plate. (a, b) Rhaister's few-shot prediction rebuilt in our pipeline: built from the other half of the test plate's cells, which shares no cell or control cell with the test data, against built from the other plate. (c, d) STATE retrained on the test plate against STATE retrained on the other plate, on held-out cell lines. Dashed: equality. Solid: the line whose slope is the ratio of the mean scores.}
  \label{fig:sourceall}
\end{figure}

\textbf{The rebuilt Rhaister prediction.} On the 93 drug--dose conditions of Tahoe-100M, with responses centred within each cell line, a half of plate 6 correlates with the other half at $0.69$. The reported prediction uses the published ridge penalty. As sensitivity checks, and as correlations with a half of plate 6: the additive part alone scores $0.63$ built from plate 6 and $0.41$ built from plate 14; with ten times the ridge penalty, the full prediction scores $0.73$ and $0.43$; built from the other half of plate 6, it scores $0.74$ ($0.72$--$0.75$). With plate 14 as the test data, on the same conditions and genes, the full prediction scores $1.21$ of that plate's split-half ceiling built from plate 14, $1.16$ from the other half of plate 14 and $0.71$ ($0.65$--$0.76$) from plate 6, a ratio of $0.59$ ($0.54$--$0.62$) against $0.58$ ($0.54$--$0.62$) in the other direction (\cref{fig:sourceall}). The $p$-value calibration of the published model is omitted, as it does not change predicted responses.

\textbf{Comparisons across datasets.} Because the fraction of the split-half ceiling a repeat reaches differs between datasets, scores normalized by it are on different scales. A baseline that copies each knockdown's response in K562 to an unmeasured cell type reaches $0.02$--$0.03$ of the split-half ceiling in CD4$^{+}$ T cells and $0.28$ in iPSCs, which reads as a tenfold difference in difficulty. Against the repeat each claim needs, another donor in T cells and a second screen in iPSCs, it reaches $0.16$--$0.27$ and $0.35$, about a twofold difference at most. Averaging such normalized scores across contexts, as the Virtual Cell Challenge does \citep{arc2026wrapup}, mixes these scales.

\section{STATE: the released predictions rescored, and the model retrained on one plate}
\label{app:state}
\textbf{Released predictions.} Arc Institute released the few-shot STATE model for Tahoe-100M (\texttt{ST-HVG-Tahoe}) with its predictions for five held-out cell lines (C32, HOP62, HepG2-C3A, Hs 766T, PANC-1), as mean expression per drug--dose over 2{,}000 highly variable genes identified only by position. We recovered the genes by correlating the model's own ``real'' expression, over drug--doses on a single plate, with our aggregates of the same plate: the best-matching cell line has a median correlation of $0.91$--$0.97$ (the next best $0.46$--$0.60$), and $1{,}875$ of the $2{,}000$ positions name the same gene in all five contexts. We use those of them that are unique and expressed in plate-6 vehicle cells ($678$ genes). Units are the drug--doses of the context's test pairs that plates 6 and 14 both measured, with at least 10 cells in each half ($65$ per cell line). Predicted response is the predicted mean minus the predicted vehicle mean; measured response is a half of plate 6 or 14 against the vehicle of the same plate.

Pooled over the five cell lines and centred over drug--doses within each line, the predictions reach $0.63$ ($0.61$--$0.65$) of the split-half ceiling of plate 6 and $0.63$ ($0.60$--$0.66$) of plate 14, where a replicate plate reaches $\rho = 0.58$ ($0.53$--$0.64$) on these units. The model was trained on both plates, so it scores the same against either. Without centring the predictions reach $0.30$ ($0.27$--$0.34$). The released evaluation references the predictions to the vehicle pooled over all plates, which keeps each plate's overall shift; with the test data measured against that reference too, the uncentred score rises from $0.30$ to $0.61$ ($0.59$--$0.63$) and the agreement of the two plates falls to $\rho = 0.41$, so that under that reference the model is above parity with a replicate plate: it predicts the shift the plates share, while each plate keeps its own. The main text uses the centred scores. Checks: against the model's own real expression the predictions correlate $0.89$--$0.94$, as in its evaluation; mismatching drug--doses, centred, leaves $0.03$--$0.05$.

\textbf{Retrained on one plate.} To test whether the source matters for a deep model, we retrained STATE with the released configuration (model, optimiser and data settings) on one plate each, $150$ cells per cell line and well ($0.68$ million cells, the $1{,}928$ of the $2{,}000$ highly variable genes that are in all contexts), for $24{,}000$ of the released $200{,}000$ training iterations, holding out the test drug--doses of the five cell lines on both plates, and scored as above (one seed). The model trained on plate 6 reaches $0.49$ ($0.47$--$0.51$) of the split-half ceiling of plate 6 and $0.30$ ($0.26$--$0.35$) of plate 14; the model trained on plate 14 reaches $0.48$ ($0.46$--$0.50$) of plate 14 and $0.25$ ($0.22$--$0.29$) of plate 6. The ratio of the score on the other plate to that on its own is $0.62$ and $0.52$, each interval below $1$ (bounds from the ends of the two intervals), as for the rebuilt Rhaister ($0.58$). A deep model thus shares plate-specific effects with the plate it is trained on. Its scores here are lower than the released model's $0.63$, which saw $95$ million cells.

\section{Run-specific effects in models trained on one genetic screen}
\label{app:carry}
\textbf{Measure.} For a prediction $P$ with both screens of one laboratory as labels, on the same targets and readout genes (own gene zeroed, centred over targets), let $a_6, a_8$ be its mean correlations with the day-6 and day-8 labels, and $C_6, C_8$ the split-half ceilings of the two screens. Then $c_6 = a_6/\sqrt{C_6}$ and $c_8 = a_8/\sqrt{C_8}$ are its agreements with the true responses, and $R = c_8/c_6$ equals $1$ if $P$ shares nothing with either run beyond the true response, and $\hat\rho$, the correlation between the two screens' true responses, if all that it shares with the day-6 screen is what that screen does not share with the other. A prediction that shares nothing with either run need not give exactly $1$: predictions built from another laboratory's screen agree better with the day-8 than with the day-6 screen, so we take their value $R_0$, not $1$, as the reference for sharing nothing. Controls are the complex-partner mean and the ridge regression built from the day-6 screen, from the day-8 screen and from the screen of another laboratory \citep{bradu2026}, and a target-permuted prediction; the run-specific share is $f = (R_0 - R)/(R_0 - \hat\rho)$ with $R_0$ the mean of the controls built from the other laboratory's screen. It is $0$ for a prediction that behaves like those controls and $1$ for one that behaves like a prediction built from the day-6 screen itself; above $1$, the prediction loses more between the two screens than a prediction built from the day-6 screen does. Bootstrap over protein complexes.

\textbf{TxPert.} We score the released checkpoints, which are trained on the other perturbations of the day-6 screen, on the 247 perturbations of TxPert's test split that both screens measure (3{,}556 genes, $\hat\rho = 0.79$). Controls built from the day-6 screen give $R = 0.795$ and $0.791$, at $\hat\rho$ as expected, built from the day-8 screen $1.14$ and $1.16$, and built from the other laboratory's screen $1.20$ and $1.22$. TxPert gives $0.72$ ($0.66$--$0.78$) for the graph-attention checkpoint and $0.67$ ($0.61$--$0.72$) for the Exphormer one, run-specific shares $f = 1.18$ ($1.05$--$1.48$) and $1.29$ ($1.13$--$1.66$). On the 84 of these perturbations that the other laboratory also measures, $R = 0.63$ ($0.52$--$0.73$) and $0.57$ ($0.47$--$0.66$), $f = 1.58$ and $1.77$ (both intervals above $1$), against $0.90$ and $0.83$ for the day-6-built controls. The authors compare TxPert with the agreement of half the cells against the other half, a ceiling lowered by half depth; against that, the graph-attention checkpoint reaches $0.83$ in our rescoring, a level its authors describe as approaching split-half reproducibility \citep{wenkel2026}, and against the split-half ceiling at the full depth of the test data it reaches $0.61$.

\textbf{GEARS.} On its 444 test perturbations that both screens measure (3{,}350 genes, $\hat\rho = 0.76$), GEARS \citep{roohani2024} gives $R = 0.43$ ($0.29$--$0.56$) with the gene-ontology graph and $0.48$ ($0.36$--$0.59$) with the added DepMap graph, against $0.83$ and $0.80$ for the controls built from the day-6 screen; its scores are low, so we do not give a run-specific share. With a shuffled graph, GEARS scores zero.

\textbf{The order of models.} Choosing the level changes how close a model is said to be to its ceiling, not which model is better. On the 444 genes, GEARS reaches $0.17$ of the split-half ceiling ($0.25$ with the added DepMap graph), the complex mean $0.25$ and the ridge regression $0.40$, where a second screen reaches $0.76$. GEARS is trained on other genes of the test data's own screen, so it is at the same-run level; the complex mean and the ridge regression, here fitted on the second screen, are at the same-laboratory level, and their ceiling is parity with that screen. Against its own level, each model comes closer to its ceiling, and the order of the models stays the same.

\section{Data provenance and software}
\label{app:software}
All data are public: K562 screens of \citet{replogle2022} (figshare 20029387) and \citet{bradu2026} (Zenodo 18460279); iPSC screens of \citet{feng2026} and \citet{nourreddine2024}; CD4$^{+}$ T cells of \citet{zhu2026}; Tahoe-100M \citep{zhang2026tahoe}; sci-Plex3 \citep{srivatsan2020} (GEO GSM4150378). Licences as stated by the repositories: CC BY 4.0 for the K562 screens on figshare and Zenodo, CC0 1.0 for Tahoe-100M, none stated for the GEO record of sci-Plex3; the other screens are used under the terms of their repositories. GEARS is under the MIT licence, the STATE code under CC BY-NC-SA 4.0 and its released model under Arc's non-commercial model licence, TxPert under Recursion's non-commercial licence. We redistribute only derived per-perturbation summaries. The code, to be released with the published version, contains a standalone estimator (\texttt{ceiling.py}, with a self-test on simulated measurements) that returns $\rho$, parity and the bound from the halves of any two measurements; it also contains the code that computes \cref{eq:rho} and the ceilings of every level from pseudobulk counts, the result file behind every number, figure and table, and the scripts that generate them. Intervals use 500 or 1{,}000 bootstrap resamples, as set in each script; random seeds are fixed in the scripts. STATE was retrained with \texttt{arc-state} 0.11.1 and \texttt{cell-load} 0.10.4. The estimator needs only pseudobulk counts and runs on CPU; each of the two STATE retrainings (\cref{app:state}) took about three hours on one NVIDIA RTX 5090 GPU, and each of the 18 GEARS training runs (three splits, three runs, two graphs) between one and two hours on the same kind of GPU.

\end{document}